\documentclass[aps,nofootinbib,superscriptaddress,showpacs,preprintnumbers,twocolumn]{revtex4-2}
\usepackage[colorlinks=true, pdfstartview=FitV, linkcolor=blue, citecolor=red, urlcolor=magenta]{hyperref}
\usepackage{graphicx}
\usepackage{dcolumn}
\usepackage{bm}
\usepackage{color}
\usepackage{enumitem}
\usepackage{amsmath}
\usepackage{amssymb}
\usepackage{multirow}
\usepackage{appendix}

\newcommand{\HeunC}{\mathrm{HeunC}}
\newcommand{\Pf}{\mathcal{P}}
\newcommand{\Am}{\mathcal{A}_{-}}
\newcommand{\Ap}{\mathcal{A}_{+}}

\begin{document}

\title{Quasinormal Modes of a Massive Scalar Field Coupled to the Vector Field of the Kerr--MOG Black Hole}

\author{Bakhodir Shodikulov}
\email{shodiqulovbahodir0@gmail.com}
\affiliation{National Research University TIIAME, Kori Niyoziy 39, Tashkent 100000, Uzbekistan}

\author{Bobur Turimov}
\email{bturimov@astrin.uz}
\affiliation{School of Physics, Harbin Institute of Technology, Harbin 150001, People’s Republic of China}
\affiliation{
Central Asian University,
Milliy Bog Str. 264, Tashkent 111221, Uzbekistan
}
\affiliation{
Ulugh Beg Astronomical Institute, Astronomy Str. 33, Tashkent 100052, Uzbekistan
}

\author{Ahmadjon Abdujabbarov}
\email{ahmadjon@astrin.uz}
\affiliation{School of Physics, Harbin Institute of Technology, Harbin 150001, People’s Republic of China}
\affiliation{Tashkent State Technical University, Tashkent 100095, Uzbekistan}
\affiliation{
University of Tashkent for Applied Sciences, Gavhar Str. 1, Tashkent 100149, Uzbekistan
}

\author{Chengxun Yuan}
\email{yuancx@hit.edu.cn}
\affiliation{School of Physics, Harbin Institute of Technology, Harbin 150001, People’s Republic of China}

\date{December 21, 2026}

\begin{abstract}
We study the quasinormal modes of a massive scalar field that is coupled to the background vector field of scalar--tensor--vector gravity (STVG, or MOG) and propagates on the Kerr--MOG black hole. The Klein--Gordon equation separates into a spheroidal angular equation and a radial equation. The radial equation is brought to the confluent Heun form, and all of its parameters, including the two residue coefficients that depend on the frequency, the angular eigenvalue, the scalar mass and the MOG parameter $\alpha$, are obtained in closed form. The solution that is ingoing at the event horizon is then given in terms of the confluent Heun function $\HeunC$, and its large-$r$ expansion yields a three-term recurrence relation of Leaver type. Quasinormal frequencies follow from the corresponding continued-fraction condition. We tabulate the fundamental modes for $\ell=0,\dots,3$ as functions of the rotation parameter, the MOG parameter and the scalar mass, and we show the ringdown waveforms generated by the modes. Increasing $\alpha$ lowers both the oscillation frequency and the damping rate, while a scalar mass raises the frequency and, apart from a very small non-monotonic region at small masses, weakens the damping; the effect of the mass is strongly enhanced at large $\alpha$.
\end{abstract}

\maketitle

\section{Introduction}

Black holes represent one of the most fascinating predictions of gravitational theories and provide a unique laboratory for studying the strong--field regime of gravity. When perturbed by external disturbances, black holes respond through characteristic damped oscillations known as quasinormal modes (QNMs). These oscillations depend solely on the parameters of the background spacetime and the properties of the perturbing field, making them powerful probes of the underlying gravitational theory~\cite{Chandrasekhar1983,Nollert1999,Berti2009}.

The detection of gravitational waves from black hole mergers has opened a new window into the study of QNMs, allowing direct tests of general relativity and alternative theories of gravity in the strong--field regime. In particular, the ringdown phase of a perturbed black hole is dominated by its quasinormal spectrum, which carries information about the geometry of the spacetime and possible deviations from Einstein's theory~\cite{Berti2009,Konoplya2011}.

Among various modified gravity models, scalar--tensor--vector gravity (STVG), also known as Modified Gravity (MOG), has attracted considerable attention as an alternative explanation for astrophysical observations traditionally attributed to dark matter~\cite{Moffat2006JCAP}. In this theory the gravitational interaction is modified by the presence of additional scalar and vector fields, leading to corrections to the standard Einstein equations. A rotating black hole solution in this framework is described by the Kerr--MOG spacetime~\cite{Moffat2015EPJC}, which generalizes the Kerr solution by introducing a dimensionless parameter $\alpha$ characterizing the deviation from general relativity.

Scalar field perturbations provide a useful and mathematically tractable model for wave dynamics in curved spacetime. In STVG the background vector field introduces, in addition, a direct coupling between the perturbation and the geometry, so that the dynamics of a charged scalar field in Kerr--MOG differs from that in the Kerr geometry of general relativity. Studying these perturbations therefore shows how the modified gravity affects black hole spectroscopy.

In this work we investigate massive scalar field perturbations in the Kerr--MOG spacetime. Starting from the Klein--Gordon equation with coupling to the STVG vector field, we perform separation of variables and reduce the problem to radial and angular equations. The angular equation leads to spheroidal harmonics with a separation constant $\lambda$, while the radial equation is transformed into the confluent Heun equation, whose parameters we give in closed form. The QNM spectrum is then computed with Leaver's continued-fraction method, and the results are collected in tables and in ringdown waveforms.

The paper is organized as follows. In Sect.~\ref{Sec2} we review the Kerr--MOG spacetime. In Sect.~\ref{Sec3} we derive the Klein--Gordon equation for a massive scalar field interacting with the vector field of STVG and separate the variables. In Sect.~\ref{Sec4} we solve the angular equation and reduce the radial equation to the confluent Heun form. In Sect.~\ref{Sec5} we formulate the quasinormal-mode condition. Section~\ref{Conclusions} contains the numerical results and Sect.~\ref{Sec7} our conclusions. The derivation of the Heun coefficients and the complete tables are given in the appendices. Throughout, we use the units $G=c=1$.

\section{Kerr--MOG spacetime}\label{Sec2}

The Kerr--MOG spacetime is a rotating black hole solution arising in scalar--tensor--vector gravity~\cite{Moffat2015EPJC}. In Boyer--Lindquist coordinates $(t,r,\theta,\phi)$ the metric can be written as
\begin{align}
ds^2 =& -\frac{\Delta}{\Sigma}\left(dt-a\sin^2\theta\, d\phi\right)^2
+ \frac{\Sigma}{\Delta}dr^2
+ \Sigma\, d\theta^2 \notag \\
&+ \frac{\sin^2\theta}{\Sigma}
\left[(r^2+a^2)d\phi-a\, dt\right]^2 ,
\label{metric}
\end{align}
with
\begin{align}
\Delta &= r^2-2(1+\alpha)Mr+\alpha(1+\alpha)M^2+a^2\ , \\
\Sigma &= r^2+a^2\cos^2\theta\ .
\end{align}
Here $M$ is the black hole mass, $a=J/M$ the rotation parameter and $\alpha$ the dimensionless MOG parameter. In the limit $\alpha=0$ the metric reduces to the Kerr solution. The horizons are the roots of $\Delta=0$,
\begin{equation}
r_\pm=(1+\alpha)M\pm\sqrt{(1+\alpha)M^2-a^2}\ ,
\label{horizons}
\end{equation}
so that
\begin{equation}
r_++r_-=2(1+\alpha)M,\qquad r_+r_-=a^2+\alpha(1+\alpha)M^2 ,
\end{equation}
and a black hole exists for $a\le\sqrt{1+\alpha}\,M$. Note that the product $r_+r_-$ contains the term $\alpha(1+\alpha)M^2$, so that, for $\alpha\neq0$, $r_-$ does not vanish in the non-rotating limit.

The spacetime is accompanied by the STVG vector field $\Phi_\mu$,
\begin{align}
\Phi_\mu dx^\mu =
-\frac{\sqrt{\alpha}\,Mr}{\Sigma}
\left(dt-a\sin^2\theta\, d\phi\right).
\label{vector}
\end{align}
An important feature of STVG is that massive particles experience non--geodesic motion due to this vector field~\cite{Moffat2006JCAP,TURIMOV2023PLB}. The four--acceleration of a particle of mass $m$ is
\begin{align}
w^\mu=u^\nu\nabla_\nu u^\mu
=\frac{\tilde q}{m} B^\mu_{\ \nu} u^\nu ,
\end{align}
where $u^\mu$ is the four--velocity, $\tilde q=\sqrt{\alpha}\,m$ is the coupling constant, and $B_{\mu\nu}=\partial_\mu\Phi_\nu-\partial_\nu\Phi_\mu$ is the field strength of the vector field. In the equatorial plane the potential reduces to $\Phi_t=-\sqrt{\alpha}M/r$, $\Phi_\phi=\sqrt{\alpha}Ma/r$, and the electric--type field is $B_{rt}=\sqrt{\alpha}M/r^2$.

\section{Klein--Gordon equation}\label{Sec3}

We consider a scalar field $\Psi$ of mass $\mu$ that couples to the vector potential with the coupling constant $\tilde q=\sqrt{\alpha}\,\mu$, so that the field equation is
\begin{align}
(\nabla_\mu-i\tilde q \Phi_\mu)(\nabla^\mu-i\tilde q \Phi^\mu)\Psi
-\mu^2\Psi=0 .
\label{KGeq}
\end{align}
For the potential \eqref{vector} one has $\Phi^r=\Phi^\theta=0$ and the background does not depend on $t$ and $\phi$, therefore $\nabla_\mu\Phi^\mu=0$ holds identically, and Eq.~\eqref{KGeq} takes the form
\begin{align}
\left[
\frac{1}{\sqrt{-g}}\partial_\mu
\left(\sqrt{-g}\,g^{\mu\nu}\partial_\nu\right)
-2i\tilde q \Phi^\mu\partial_\mu
-\tilde q^2 \Phi_\mu \Phi^\mu
-\mu^2
\right]\Psi=0 .
\label{KG}
\end{align}
With $\tilde q\Phi^\mu\partial_\mu=-\alpha\mu Mr\,[\,a\,\partial_\phi+(r^2+a^2)\partial_t\,]/(\Delta\Sigma)$ and $\tilde q^2\Phi_\mu\Phi^\mu=-\alpha^2\mu^2M^2r^2/(\Delta\Sigma)$, the stationarity and axial symmetry of the background allow the separation
\begin{align}
\Psi(t,r,\theta,\phi)=R(r)\,S(\theta)\,e^{-i\omega t+im\phi},
\label{Separation}
\end{align}
where $\omega$ is the (complex) frequency, and $m$ the azimuthal number. Substituting \eqref{Separation} into \eqref{KG} and multiplying by $\Sigma$, the $r$- and $\theta$-dependence separate, and with the separation constant $\lambda$ we obtain
\begin{align}
&\frac{d}{dr}\!\left(\Delta\frac{dR}{dr}\right)
+\left[\frac{\Pf(r)^2}{\Delta}-\Lambda(r)\right]R=0 ,
\label{Radial}\\[2pt]
&\frac{1}{\sin\theta}\frac{d}{d\theta}\!\left(\sin\theta\frac{dS}{d\theta}\right)\nonumber\\
&\quad+\Big[\lambda-a^2\omega^2+a^2(\omega^2-\mu^2)\cos^2\theta-\frac{m^2}{\sin^2\theta}\Big]S=0 ,
\label{Angular}
\end{align}
where
\begin{align}
\Pf(r)&=(r^2+a^2)\,\omega-am-\alpha\mu M r ,\label{Pdef}\\
\Lambda(r)&=\lambda+\mu^2r^2-2am\omega .\label{Ldef}
\end{align}
The radial equation \eqref{Radial} contains the MOG parameter $\alpha$ through $\Delta$ and through the coupling term $\alpha\mu Mr$ in $\Pf(r)$. For $\alpha=0$ it reduces to the radial equation of a massive scalar field in Kerr spacetime, and for $\alpha=\mu=a=0$ to the Regge--Wheeler scalar equation.

\section{Solutions of the angular and radial equations}\label{Sec4}

\subsection{Angular equation}

With $x=\cos\theta$ and
\begin{equation}
c=a\sqrt{\mu^2-\omega^2},\qquad \lambda=E_{\ell m}(c)+a^2\mu^2 ,
\label{lambda}
\end{equation}
Eq.~\eqref{Angular} becomes the spheroidal equation
\begin{equation}
\frac{d}{dx}\!\left[(1-x^2)\frac{dS}{dx}\right]+\Big[E_{\ell m}(c)+c^2(1-x^2)-\frac{m^2}{1-x^2}\Big]S=0 .
\label{Spheroidal}
\end{equation}
Regularity at $x=\pm1$ selects a discrete set of eigenvalues $E_{\ell m}(c)$, $\ell\ge|m|$, with eigenfunctions $S_{\ell m}$ that are the spheroidal harmonics. They are analytic in $c^2$, and since $\omega$ is complex for a QNM, $c$ and $E_{\ell m}$ are complex. For small $c$,
\begin{equation}
E_{\ell m}(c)=\ell(\ell+1)-\frac{2(\ell^2+\ell+m^2-1)}{(2\ell-1)(2\ell+3)}\,c^2+\mathcal{O}(c^4),
\end{equation}
and for $a=0$ one recovers the associated Legendre functions, $S=P_\ell^m(\cos\theta)$ with $\lambda=\ell(\ell+1)$. In the numerical work below $E_{\ell m}(c)$ and $S_{\ell m}$ are evaluated with the built--in spheroidal functions (\texttt{SpheroidalEigenvalue}, \texttt{SpheroidalS1}) continued to complex $c$.

\subsection{Radial equation and its reduction to the confluent Heun equation}

Equation \eqref{Radial} has regular singular points at the horizons $r=r_\pm$ and an irregular singular point at infinity. We map the interval between the horizons to $[0,1]$,
\begin{equation}
z=\frac{r-r_-}{r_+-r_-},\qquad r(z)=r_-+\xi\, z,\qquad \xi\equiv r_+-r_- ,
\label{zmap}
\end{equation}
so that the inner horizon is at $z=0$, the outer horizon at $z=1$, and spatial infinity at $z\to\infty$. Since $\Delta=\xi^2z(z-1)$ and $\Delta'=\xi(2z-1)$, Eq.~\eqref{Radial} becomes
\begin{equation}
R''+\Big(\frac1z+\frac1{z-1}\Big)R'
+\frac{\Pf^2-\xi^2z(z-1)\Lambda}{\xi^2z^2(z-1)^2}\,R=0 ,
\label{Rz}
\end{equation}
where primes now denote $d/dz$ and $\Pf$, $\Lambda$ are evaluated at $r(z)$. To remove the singular behavior at the horizons and to fix the behavior at infinity we use the ansatz
\begin{equation}
R(z)=e^{\epsilon z/2}\,z^{\gamma/2}\,(z-1)^{\delta/2}\,U(z).
\label{HeunAnsatz}
\end{equation}
The coefficients of the double poles $z^{-2}$ and $(z-1)^{-2}$ and the constant term in the equation for $U$ vanish if
\begin{align}
\gamma&=-\frac{2i\,\Pf(r_-)}{\xi}=\frac{2i\left[am+\alpha\mu M r_--(a^2+r_-^2)\omega\right]}{r_+-r_-},\label{gam}\\
\delta&=-\frac{2i\,\Pf(r_+)}{\xi}=\frac{2i\left[am+\alpha\mu M r_+-(a^2+r_+^2)\omega\right]}{r_+-r_-},\label{del}\\
\epsilon&=2i\,(r_+-r_-)\,k,\qquad k=\sqrt{\omega^2-\mu^2}.\label{eps}
\end{align}
Each of these conditions is quadratic, so that there is a second branch with the opposite sign. The physical branch is fixed by the boundary conditions. Close to the outer horizon $R\sim(r-r_+)^{\delta/2}=\exp[-i(\omega-\omega_+)r_*]$ with $dr_*/dr=(r^2+a^2)/\Delta$ and $\omega_+=(am+\alpha\mu Mr_+)/(r_+^2+a^2)$, which is purely ingoing, as required. At infinity, $e^{\epsilon z/2}=e^{ik(r-r_-)}$ is an outgoing wave for $\mathrm{Re}\,k>0$ (the branch of the square root in \eqref{eps}). The sign of $\gamma$ only fixes the representation of the solution by the factor $z^{\gamma/2}$ and does not influence the solution that is regular at $z=1$, which is what we need below.

With these choices Eq.~\eqref{Rz} becomes the confluent Heun equation
\begin{equation}
U''+\Big(\epsilon+\frac{1+\gamma}{z}+\frac{1+\delta}{z-1}\Big)U'
+\Big(\frac{\Am}{z}+\frac{\Ap}{z-1}\Big)U=0 ,
\label{Heun}
\end{equation}
where $\Am$ and $\Ap$ are the residues of the potential term at the inner and the outer horizon. They are obtained in closed form (Appendix~\ref{AppA}):
\begin{align}
\Am&=\tfrac12(1+\gamma)(\epsilon-\gamma-\delta)+i\gamma\,\Pf'(r_-)+\Lambda(r_-),\label{Am}\\
\Ap&=\tfrac12(1+\delta)(\epsilon+\gamma+\delta)+i\delta\,\Pf'(r_+)-\Lambda(r_+),\label{Ap}
\end{align}
with $\Pf'(r)=2r\omega-\alpha\mu M$ and $\Lambda(r)=\lambda+\mu^2r^2-2am\omega$ given in Eq.~\eqref{Ldef}, evaluated at the horizons. All the dependence on $\lambda$ (and hence on $a$, $m$, $\ell$) enters only through $\Lambda(r_\pm)$, i.e.\ through the combination $\lambda+\mu^2r_\pm^2$. In terms of the usual form of the confluent Heun equation~\cite{Ronveaux1995},
\[
U''+\Big(\epsilon+\frac{\gamma_H}{z}+\frac{\delta_H}{(z-1)}\Big)U'+\frac{(\alpha_Hz-q_H)}{z(z-1)}U=0
\]

Eq.~\eqref{Heun} has
\begin{align}
\gamma_H&=1+\gamma,\quad \delta_H=1+\delta,\quad \epsilon_H=\epsilon,\nonumber\\
\alpha_H&=\Am+\Ap,\quad q_H=\Am .
\end{align}
We denote by $\HeunC(q,\alpha,\gamma,\delta,\epsilon,x)$ the solution of
\begin{equation}
y''+\Big(\frac{\gamma}{x}+\frac{\delta}{x-1}+\epsilon\Big)y'+\frac{\alpha x-q}{x(x-1)}\,y=0
\label{HeunStd}
\end{equation}
that is analytic at $x=0$ and equal to $1$ there. The general solution of Eq.~\eqref{Heun}, written with the two Frobenius solutions at the inner horizon $z=0$ (exponents $0$ and $-\gamma$), is
\begin{widetext}
\begin{align}
U(z)={}&C_1\,\HeunC\big(\Am,\,\Am+\Ap,\,1+\gamma,\,1+\delta,\,\epsilon,\,z\big)\nonumber\\
&+C_2\,z^{-\gamma}\,\HeunC\big(\Am-\gamma(\epsilon-1-\delta),\,\Am+\Ap-\gamma\epsilon,\,1-\gamma,\,1+\delta,\,\epsilon,\,z\big).
\label{Ugen}
\end{align}
\end{widetext}
All parameters can be written out explicitly. For this we use the units $2M=1$, in which $r_++r_-=1+\alpha$ and $r_-$ is the only horizon parameter that appears, and we write $\kappa=-i\sqrt{\omega^2-\mu^2}$, i.e.\ $\kappa^2=\mu^2-\omega^2$ on the branch of the quasinormal modes ($\mathrm{Re}\sqrt{\omega^2-\mu^2}>0$). Then Eqs.~\eqref{gam}--\eqref{eps} become
\begin{align}
\gamma&=\frac{i\left[2am+\alpha\mu r_--2(a^2+r_-^2)\omega\right]}{1-2r_-+\alpha},\\
\delta&=-\frac{i\left[-2am+2a^2\omega+(r_--1-\alpha)\left(\alpha\mu+2(r_--1-\alpha)\omega\right)\right]}{1-2r_-+\alpha},\\
\epsilon&=2(r_--r_+)\,\kappa ,
\end{align}
and the residues \eqref{Am}--\eqref{Ap} take the expanded form
\begin{widetext}
\begin{align}
\mathcal{A}_{-} ={}& \frac{1}{4}\Big[4\,\lambda-\alpha^{2}\,\mu^{2}+2\,i\,\omega-8\,a\,m\,\omega+2\,i\,\alpha\,\omega+2\,\alpha\,\mu\,\omega\nonumber\\
&\qquad +2\,\alpha^{2}\,\mu\,\omega-\omega^{2}-2\,\alpha\,\omega^{2}-\alpha^{2}\,\omega^{2}\nonumber\\
&\qquad +4\,r_{-}^{2}\,\left(\mu-\omega\right)\,\left(\mu+\omega\right)-4\,\kappa-8\,i\,a\,m\,\kappa+8\,r_{-}\,\kappa-4\,\alpha\,\kappa\nonumber\\
&\qquad -4\,i\,r_{-}\,\alpha\,\mu\,\kappa+8\,i\,a^{2}\,\omega\,\kappa+8\,i\,r_{-}^{2}\,\omega\,\kappa\nonumber\\
&\qquad -4\,r_{-}\,\omega\,\left(i+\omega+\alpha\,\left(-\mu+\omega\right)\right)\nonumber\\
&\qquad +\frac{2\,i\,\left(4\,a\,m-4\,a^{2}\,\omega+\left(1+\alpha\right)\,\left(\alpha\,\mu-\left(1+\alpha\right)\,\omega\right)\right)}{-1+2\,r_{-}-\alpha}\nonumber\\
&\qquad +\frac{\left(-4\,a\,m+4\,a^{2}\,\omega+\left(1+\alpha\right)\,\left(\omega+\alpha\,\left(-\mu+\omega\right)\right)\right)^{2}}{\left(1-2\,r_{-}+\alpha\right)^{2}}\Big],
\label{AmExpl}\\[8pt]
\mathcal{A}_{+} ={}& \frac{1}{4}\Big[-4\,\lambda-4\,\mu^{2}-8\,\alpha\,\mu^{2}-3\,\alpha^{2}\,\mu^{2}-2\,i\,\omega+8\,a\,m\,\omega-2\,i\,\alpha\,\omega\nonumber\\
&\qquad -6\,\alpha\,\mu\,\omega-6\,\alpha^{2}\,\mu\,\omega+9\,\omega^{2}+18\,\alpha\,\omega^{2}\nonumber\\
&\qquad +9\,\alpha^{2}\,\omega^{2}-4\,\kappa-8\,i\,a\,m\,\kappa+8\,r_{-}\,\kappa-4\,\alpha\,\kappa\nonumber\\
&\qquad -4\,i\,\alpha\,\mu\,\kappa+4\,i\,r_{-}\,\alpha\,\mu\,\kappa-4\,i\,\alpha^{2}\,\mu\,\kappa+8\,i\,\omega\,\kappa\nonumber\\
&\qquad +8\,i\,a^{2}\,\omega\,\kappa-16\,i\,r_{-}\,\omega\,\kappa+8\,i\,r_{-}^{2}\,\omega\,\kappa\nonumber\\
&\qquad +16\,i\,\alpha\,\omega\,\kappa-16\,i\,r_{-}\,\alpha\,\omega\,\kappa+8\,i\,\alpha^{2}\,\omega\,\kappa\nonumber\\
&\qquad +4\,r_{-}^{2}\,\left(-\mu^{2}+\omega^{2}\right)\nonumber\\
&\qquad +4\,r_{-}\,\left(2\,\left(1+\alpha\right)\,\mu^{2}+\alpha\,\mu\,\omega+\omega\,\left(i-3\,\left(1+\alpha\right)\,\omega\right)\right)\nonumber\\
&\qquad +\frac{2\,i\,\left(4\,a\,m-4\,a^{2}\,\omega+\left(1+\alpha\right)\,\left(\alpha\,\mu-\left(1+\alpha\right)\,\omega\right)\right)}{1-2\,r_{-}+\alpha}\nonumber\\
&\qquad -\frac{\left(-4\,a\,m+4\,a^{2}\,\omega+\left(1+\alpha\right)\,\left(\omega+\alpha\,\left(-\mu+\omega\right)\right)\right)^{2}}{\left(1-2\,r_{-}+\alpha\right)^{2}}\Big].
\label{ApExpl}
\end{align}
\end{widetext}
Here $\lambda=E_{\ell m}(c)+a^2\mu^2$ is the separation constant of Eq.~\eqref{lambda}, and the expressions are algebraically equal to the compact forms \eqref{Am}--\eqref{Ap}. Note that the principal value of $\sqrt{(\mu-\omega)(\mu+\omega)}$, as returned by computer-algebra systems, has the opposite sign to $\kappa$ for a quasinormal mode, so $\kappa$ must be used as defined above.

The physical solution is, however, not the one with $C_2=0$: the relevant solution is the one regular at the outer horizon $z=1$, which is a particular combination of the two solutions in Eq.~\eqref{Ugen}, and it is convenient to expand about that point. Putting $x=1-z$, the Heun equation maps onto itself with the roles of the singular points exchanged and $\epsilon\to-\epsilon$, so that the solution that is regular at $z=1$ is
\begin{align}
U(z)={}&C\;\HeunC\!\big(-\Ap,\,-(\Am+\Ap),\nonumber\\
&\qquad\quad 1+\delta,\,1+\gamma,\,-\epsilon,\,1-z\big).
\label{Usol}
\end{align}
The second independent solution behaves as $(z-1)^{-\delta}$ at $z=1$; together with the prefactor in \eqref{HeunAnsatz} it is $\sim(r-r_+)^{-\delta/2}$, i.e.\ outgoing from the horizon, and has to be discarded. The radial function of the quasinormal modes is therefore
\begin{align}
R(r)={}&C\,e^{\epsilon z/2}\,z^{\gamma/2}\,(z-1)^{\delta/2}\nonumber\\
&\times\HeunC\!\big(-\Ap,\,-\Am-\Ap,\nonumber\\
&\qquad\quad 1+\delta,\,1+\gamma,\,-\epsilon,\,1-z\big),
\label{Rsol}
\end{align}
with $z=(r-r_-)/(r_+-r_-)$, $\gamma,\delta,\epsilon$ from \eqref{gam}--\eqref{eps} and $\Am,\Ap$ from \eqref{Am}--\eqref{Ap}. For generic complex $\omega$ this solution, which is purely ingoing at $r=r_+$, contains both an outgoing and an ingoing wave at infinity. The quasinormal frequencies are the values of $\omega$ for which the ingoing wave is absent; this is the subject of the next section.

\section{Quasinormal modes}\label{Sec5}

At large $z$ the two independent behaviors of $U$ are $U\sim z^{-\sigma}$ and $U\sim e^{-\epsilon z}z^{\sigma-\gamma-\delta-2}$, with
\begin{equation}
\sigma=\frac{\Am+\Ap}{\epsilon},
\label{sigma}
\end{equation}
which in Eq.~\eqref{HeunAnsatz} correspond to the outgoing wave $R\sim e^{ikr}r^{(\gamma+\delta)/2-\sigma}$ and the ingoing wave $R\sim e^{-ikr}r^{\sigma-(\gamma+\delta)/2-2}$. A quasinormal mode is a solution for which the second behavior is absent. Following Leaver~\cite{Leaver1985}, we expand $U$ in the variable $u=(z-1)/z$, which maps the region $r_+<r<\infty$ onto $0<u<1$,
\begin{equation}
U(z)=z^{-\sigma}\sum_{n=0}^{\infty}b_n\,u^n,\qquad u=\frac{z-1}{z}.
\label{Leaver}
\end{equation}
Substituting this series into Eq.~\eqref{Heun} gives a three-term recurrence relation,
\begin{equation}
\alpha_nb_{n+1}+\beta_nb_n+\gamma_nb_{n-1}=0,\qquad n\ge1,\qquad \alpha_0b_1+\beta_0b_0=0,
\label{rec}
\end{equation}
with the coefficients
\begin{align}
\alpha_n&=(n+1)(n+1+\delta),\nonumber\\
\beta_n&=-2n^2+n(\gamma-\delta-2\sigma+\epsilon)+\Ap-\sigma(1+\delta),\label{rec2}\\
\gamma_n&=(n-1+\sigma)(n-1+\sigma-\gamma).\nonumber
\end{align}
The series converges at $u=1$ (spatial infinity) only for the minimal solution of the recurrence, which is the QNM condition. This is equivalent to the continued-fraction equation
\begin{equation}
\beta_0-\cfrac{\alpha_0\gamma_1}{\beta_1-\cfrac{\alpha_1\gamma_2}{\beta_2-\cfrac{\alpha_2\gamma_3}{\beta_3-\cdots}}}=0 .
\label{CF}
\end{equation}
The quasinormal frequencies are the complex roots $\omega$ of Eq.~\eqref{CF}, in which $\gamma,\delta,\epsilon,\sigma,\Am,\Ap$ and $\lambda$ all depend on $\omega$ through Eqs.~\eqref{lambda}, \eqref{gam}--\eqref{eps}, \eqref{Am}--\eqref{Ap} and \eqref{sigma}. For the numerical evaluation, the continued fraction is truncated at $N=300$ terms and evaluated from the bottom up, $t_n=\gamma_n/(\beta_n-\alpha_nt_{n+1})$, so that the left-hand side of \eqref{CF} is $\beta_0-\alpha_0t_1$. The roots are found with a complex secant method. Starting from the Schwarzschild root, the parameters $(a,\alpha,\mu)$ are increased in small steps, each step using the previous root as the starting value, which keeps the iteration on the fundamental mode. The coefficients of the series, $b_n=\prod_{k\le n}(-t_k)$, then give the radial function of the mode.

We have checked the formulae of this section in three ways. (i) The closed forms \eqref{Am}--\eqref{Ap} agree with the residues of Eq.~\eqref{Rz} computed by direct numerical contour integration to $10^{-15}$, and the double poles vanish to the same precision. (ii) The series \eqref{Leaver}, at a QNM frequency, coincides with the $\HeunC$ solution \eqref{Usol} to $10^{-15}$ at several points $z$. (iii) The resulting radial function satisfies Eq.~\eqref{Radial} with a relative residual below $10^{-5}$ (limited by the finite-difference evaluation of the derivatives) from $1.01\,r_+$ out to $r=20M$, including for a rotating mode with $\alpha\neq0$ and $\mu\neq0$. The roots do not change at the level of $10^{-10}$ when the truncation $N$ is varied between $100$ and $600$.

\section{Results and discussion}\label{Conclusions}

We now present the fundamental ($n=0$) quasinormal frequencies for $\ell=0,\dots,3$. All frequencies are given in units of $M$ (that is, $M\omega$), and the scalar mass is measured by $M\mu$. The MOG parameter $\alpha$ takes values between $0$ and $1$. The complete data are collected in Appendix~\ref{AppB}; here we discuss the main tables.

\subsection{Non-rotating case}

For $\alpha=\mu=0$ the calculation reproduces the known Schwarzschild scalar values $M\omega=0.11045-0.10490\,i$, $0.29294-0.09766\,i$, $0.48364-0.09676\,i$ and $0.67537-0.09650\,i$ for $\ell=0,\dots,3$~\cite{Berti2009,Konoplya2011} (Table~\ref{TabI}, first row). Table~\ref{TabI} shows the effect of the MOG parameter. Increasing $\alpha$ lowers both the oscillation frequency and the damping rate. For $\ell=2$, $\alpha=0.5$ reduces $\mathrm{Re}\,M\omega$ and $|\mathrm{Im}\,M\omega|$ to $71\%$ and $68\%$ of their Schwarzschild values, and $\alpha=1$ to $55\%$ and $51\%$. This is the expected behavior of a black hole whose effective gravitational mass $(1+\alpha)M$ grows with $\alpha$, since the horizon $r_+=(1+\alpha)M+\sqrt{(1+\alpha)M^2}$ moves outward and the characteristic frequencies scale inversely with its size. The variation is not, however, a simple rescaling: the ratios above differ from $1/(1+\alpha)$ and between the real and imaginary parts, because $r_+r_-$ contains $\alpha(1+\alpha)M^2$.

\begin{table*}[t]
\centering
\caption{Fundamental scalar QNM frequencies $M\omega$ of the Schwarzschild--MOG black hole ($a=0$, $\mu=0$) for $\ell=0,\dots,3$ and several values of $\alpha$.}
\label{TabI}
\footnotesize\setlength{\tabcolsep}{4pt}
\begin{tabular}{c|cccc}
\hline\hline
$\alpha\ \backslash\ \ell$ & $0$ & $1$ & $2$ & $3$ \\
\hline
$0$ & $0.11045-0.10490\,i$ & $0.29294-0.09766\,i$ & $0.48364-0.09676\,i$ & $0.67537-0.09650\,i$ \\
$0.05$ & $0.10609-0.10009\,i$ & $0.28127-0.09324\,i$ & $0.46435-0.09239\,i$ & $0.64841-0.09214\,i$ \\
$0.1$ & $0.10206-0.09569\,i$ & $0.27053-0.08919\,i$ & $0.44660-0.08838\,i$ & $0.62361-0.08815\,i$ \\
$0.2$ & $0.09490-0.08793\,i$ & $0.25143-0.08205\,i$ & $0.41502-0.08132\,i$ & $0.57950-0.08111\,i$ \\
$0.3$ & $0.08871-0.08131\,i$ & $0.23493-0.07594\,i$ & $0.38776-0.07528\,i$ & $0.54142-0.07509\,i$ \\
$0.5$ & $0.07852-0.07060\,i$ & $0.20785-0.06605\,i$ & $0.34301-0.06550\,i$ & $0.47892-0.06534\,i$ \\
$0.75$ & $0.06872-0.06053\,i$ & $0.18186-0.05674\,i$ & $0.30008-0.05628\,i$ & $0.41896-0.05615\,i$ \\
$1$ & $0.06113-0.05291\,i$ & $0.16177-0.04968\,i$ & $0.26691-0.04929\,i$ & $0.37264-0.04918\,i$ \\
\hline\hline
\end{tabular}
\end{table*}

\begin{table*}[t]
\centering
\caption{Fundamental QNM frequencies $M\omega$ for $\ell=2$, $a=0$, as a function of the MOG parameter $\alpha$ (rows) and the scalar mass $M\mu$ (columns).}
\label{TabII}
\footnotesize\setlength{\tabcolsep}{2pt}
\begin{tabular}{c|cccccc}
\hline\hline
$\alpha$ \textbackslash\ $M\mu$ & $0$ & $0.025$ & $0.05$ & $0.1$ & $0.15$ & $0.2$ \\
\hline
$0$ & $0.4836-0.0968\,i$ & $0.4838-0.0967\,i$ & $0.4844-0.0965\,i$ & $0.4868-0.0957\,i$ & $0.4908-0.0943\,i$ & $0.4963-0.0924\,i$ \\
$0.05$ & $0.4644-0.0924\,i$ & $0.4650-0.0923\,i$ & $0.4660-0.0922\,i$ & $0.4692-0.0914\,i$ & $0.4741-0.0900\,i$ & $0.4807-0.0881\,i$ \\
$0.1$ & $0.4466-0.0884\,i$ & $0.4476-0.0884\,i$ & $0.4490-0.0882\,i$ & $0.4531-0.0874\,i$ & $0.4589-0.0861\,i$ & $0.4664-0.0842\,i$ \\
$0.2$ & $0.4150-0.0813\,i$ & $0.4167-0.0813\,i$ & $0.4188-0.0812\,i$ & $0.4245-0.0805\,i$ & $0.4319-0.0792\,i$ & $0.4411-0.0773\,i$ \\
$0.3$ & $0.3878-0.0753\,i$ & $0.3901-0.0753\,i$ & $0.3928-0.0752\,i$ & $0.3998-0.0745\,i$ & $0.4087-0.0732\,i$ & $0.4194-0.0713\,i$ \\
$0.5$ & $0.3430-0.0655\,i$ & $0.3463-0.0656\,i$ & $0.3502-0.0655\,i$ & $0.3595-0.0648\,i$ & $0.3708-0.0635\,i$ & $0.3842-0.0616\,i$ \\
$0.75$ & $0.3001-0.0563\,i$ & $0.3044-0.0564\,i$ & $0.3094-0.0563\,i$ & $0.3210-0.0557\,i$ & $0.3350-0.0543\,i$ & $0.3512-0.0524\,i$ \\
$1$ & $0.2669-0.0493\,i$ & $0.2721-0.0494\,i$ & $0.2779-0.0494\,i$ & $0.2916-0.0487\,i$ & $0.3077-0.0473\,i$ & $0.3263-0.0453\,i$ \\
\hline\hline
\end{tabular}
\end{table*}

Table~\ref{TabII} shows the combined dependence on $\alpha$ and $M\mu$ for $\ell=2$. For fixed $\alpha$ the real part increases with the scalar mass, and, for the larger masses, the modulus of the imaginary part decreases, so that the modes live longer, as is known for massive fields. The mass effect is small for $\alpha=0$: raising $M\mu$ from $0$ to $0.2$ changes $\mathrm{Re}\,M\omega$ by $+2.6\%$ and $|\mathrm{Im}\,M\omega|$ by $-4.5\%$. It grows strongly with $\alpha$, to $+12\%$ and $-6.0\%$ for $\alpha=0.5$, and to $+22\%$ and $-8.1\%$ for $\alpha=1$. Two effects plausibly contribute: at large $\alpha$ the oscillation frequency is smaller, so that the same $M\mu$ is closer to $\mathrm{Re}\,M\omega$, and the coupling $\tilde q=\sqrt\alpha\,\mu$ to the vector field grows with $\alpha$. For $\alpha\ge0.1$ the damping rate is slightly non-monotonic at small mass: $|\mathrm{Im}\,M\omega|$ first increases, by at most $0.35\%$ (for $M\mu\le0.05$), before it decreases. For example, for $\ell=2$ and $\alpha=1$, $\mathrm{Im}\,M\omega=-0.04929,\,-0.04944,\,-0.04939$ at $M\mu=0,\,0.025,\,0.05$. For $\alpha=0$ the decrease is monotonic.

\subsection{Rotating case}

The dependence on the rotation parameter for $\ell=m=2$ and $\mu=0$ is given in Table~\ref{TabIII}. For the co-rotating mode $m=2$ the real part increases with $a/M$, from $0.4836$ at $a=0$ to $0.5171,\,0.5596,\,0.6174,\,0.7068$ at $a/M=0.2,\,0.4,\,0.6,\,0.8$ (for $\alpha=0$), while the modulus of the imaginary part decreases, from $0.0968$ to $0.0815$. This is the usual behavior of co-rotating modes as the extremal limit is approached, where $\mathrm{Re}\,M\omega\to m/2$ and the damping rate vanishes. The modes with $m=0$ depend only weakly on the spin (Appendix~\ref{AppB}): at $a/M=0.8$ one finds $0.5071-0.0897\,i$. The parameter $\alpha$ has the same effect as for $a=0$: it lowers both $\mathrm{Re}\,M\omega$ and $|\mathrm{Im}\,M\omega|$ at every spin (rows of Table~\ref{TabIII}), e.g.\ for $a/M=0.6$ from $0.6174$ at $\alpha=0$ to $0.3055$ at $\alpha=1$. Table~\ref{TabIV} gives the dependence on $M\mu$ for $a/M=0.6$; as for $a=0$, the mass raises $\mathrm{Re}\,M\omega$ and, for the larger masses, lowers $|\mathrm{Im}\,M\omega|$.

\begin{table*}[t]
\centering
\caption{Fundamental QNM frequencies $M\omega$ for $\ell=m=2$, $\mu=0$: dependence on the rotation parameter $a/M$ (rows) and the MOG parameter $\alpha$ (columns). The first row is the non-rotating case.}
\label{TabIII}
\footnotesize\setlength{\tabcolsep}{2pt}
\begin{tabular}{c|ccccccc}
\hline\hline
$a/M$ \textbackslash\ $\alpha$ & $0$ & $0.1$ & $0.2$ & $0.3$ & $0.5$ & $0.75$ & $1$ \\
\hline
$0$ & $0.4836-0.0968\,i$ & $0.4466-0.0884\,i$ & $0.4150-0.0813\,i$ & $0.3878-0.0753\,i$ & $0.3430-0.0655\,i$ & $0.3001-0.0563\,i$ & $0.2669-0.0493\,i$ \\
$0.2$ & $0.5171-0.0964\,i$ & $0.4754-0.0880\,i$ & $0.4401-0.0810\,i$ & $0.4098-0.0749\,i$ & $0.3605-0.0652\,i$ & $0.3137-0.0560\,i$ & $0.2779-0.0490\,i$ \\
$0.4$ & $0.5596-0.0949\,i$ & $0.5114-0.0868\,i$ & $0.4711-0.0799\,i$ & $0.4368-0.0740\,i$ & $0.3815-0.0644\,i$ & $0.3298-0.0553\,i$ & $0.2905-0.0485\,i$ \\
$0.6$ & $0.6174-0.0912\,i$ & $0.5592-0.0838\,i$ & $0.5113-0.0775\,i$ & $0.4712-0.0719\,i$ & $0.4076-0.0629\,i$ & $0.3491-0.0542\,i$ & $0.3055-0.0476\,i$ \\
$0.8$ & $0.7068-0.0815\,i$ & $0.6295-0.0767\,i$ & $0.5683-0.0720\,i$ & $0.5184-0.0676\,i$ & $0.4418-0.0599\,i$ & $0.3736-0.0522\,i$ & $0.3239-0.0461\,i$ \\
\hline\hline
\end{tabular}
\end{table*}

\begin{table*}[t]
\centering
\caption{Fundamental QNM frequencies $M\omega$ for $\ell=m=2$ and $a/M=0.6$ as a function of $\alpha$ (rows) and $M\mu$ (columns).}
\label{TabIV}
\footnotesize\setlength{\tabcolsep}{2pt}
\begin{tabular}{c|ccccc}
\hline\hline
$\alpha$ \textbackslash\ $M\mu$ & $0$ & $0.025$ & $0.05$ & $0.1$ & $0.15$ \\
\hline
$0$ & $0.6174-0.0912\,i$ & $0.6175-0.0912\,i$ & $0.6178-0.0911\,i$ & $0.6193-0.0907\,i$ & $0.6216-0.0901\,i$ \\
$0.1$ & $0.5592-0.0838\,i$ & $0.5602-0.0838\,i$ & $0.5614-0.0838\,i$ & $0.5648-0.0834\,i$ & $0.5692-0.0828\,i$ \\
$0.2$ & $0.5113-0.0775\,i$ & $0.5131-0.0775\,i$ & $0.5151-0.0774\,i$ & $0.5201-0.0771\,i$ & $0.5263-0.0764\,i$ \\
$0.3$ & $0.4712-0.0719\,i$ & $0.4736-0.0720\,i$ & $0.4764-0.0719\,i$ & $0.4828-0.0716\,i$ & $0.4905-0.0709\,i$ \\
$0.5$ & $0.4076-0.0629\,i$ & $0.4111-0.0629\,i$ & $0.4151-0.0629\,i$ & $0.4240-0.0626\,i$ & $0.4344-0.0619\,i$ \\
$0.75$ & $0.3491-0.0542\,i$ & $0.3538-0.0543\,i$ & $0.3588-0.0543\,i$ & $0.3703-0.0539\,i$ & $0.3834-0.0532\,i$ \\
$1$ & $0.3055-0.0476\,i$ & $0.3110-0.0477\,i$ & $0.3170-0.0477\,i$ & $0.3305-0.0473\,i$ & $0.3459-0.0464\,i$ \\
\hline\hline
\end{tabular}
\end{table*}

\subsection{Ringdown waveforms}

\begin{figure}[t]
\centering
\includegraphics[width=\columnwidth]{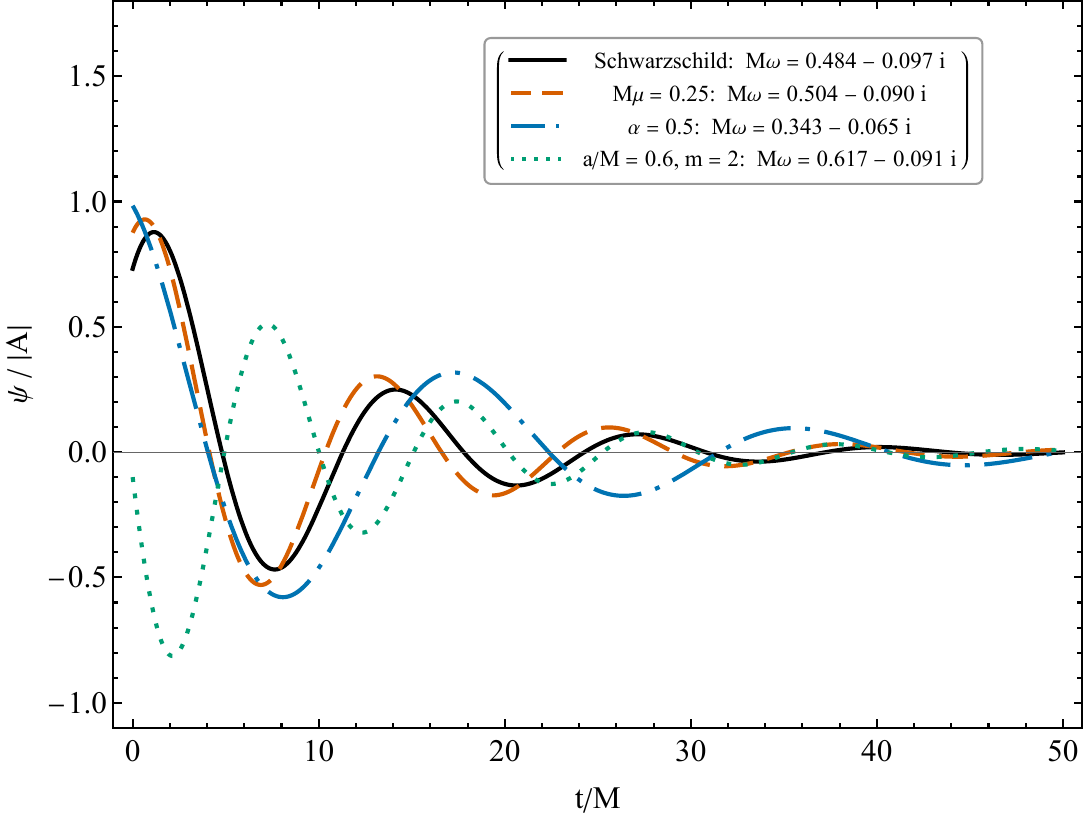}
\caption{Ringdown waveform $\Psi(t)/|A|$ of the fundamental $\ell=2$ mode at $r_0=6M$, $\theta_0=\pi/2$, $\phi_0=0$, for the Schwarzschild black hole, a massive field ($M\mu=0.25$), $\alpha=0.5$, and a Kerr black hole with $a/M=0.6$, $m=2$. The values of $M\omega$ are given in the legend.}
\label{FigW}
\end{figure}

\begin{figure}[t]
\centering
\includegraphics[width=\columnwidth]{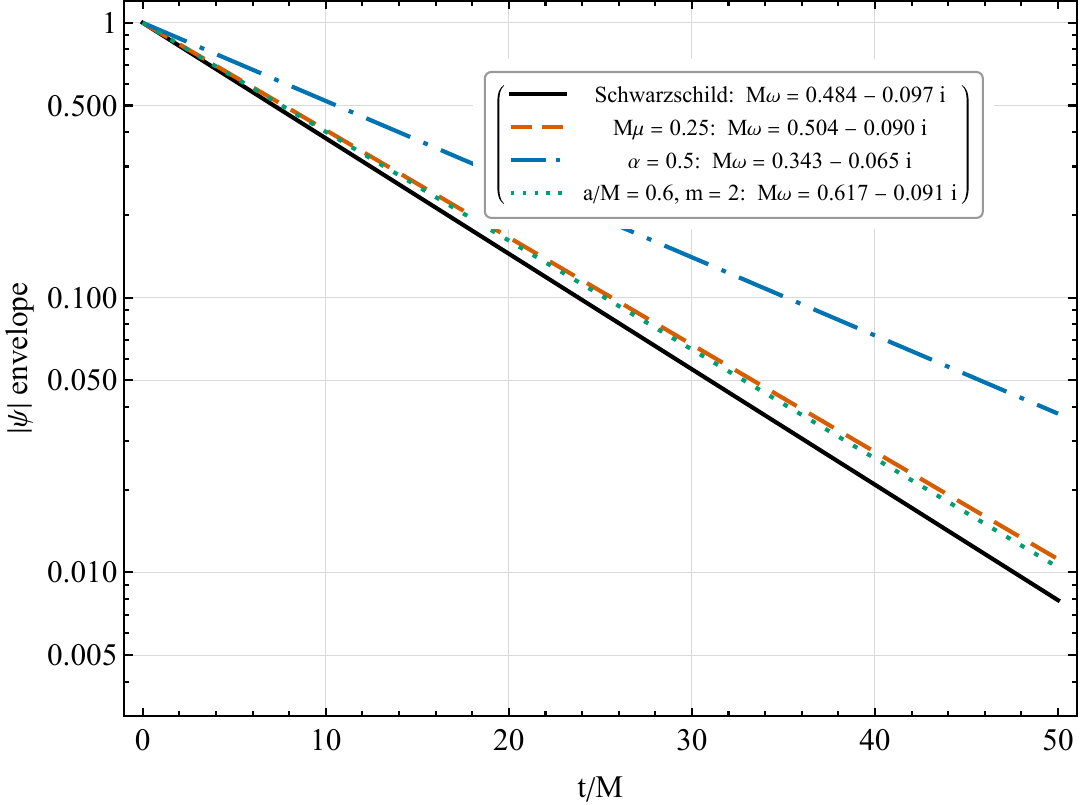}
\caption{Envelope $e^{\,\mathrm{Im}\,\omega\,t}$ of the waveforms of Fig.~\ref{FigW} (logarithmic scale). The slope of each line is proportional to $\mathrm{Im}\,M\omega$.}
\label{FigE}
\end{figure}

The field generated by a single quasinormal mode, observed at a point $(r_0,\theta_0,\phi_0)$, is
\begin{align}
\Psi(t)&=\mathrm{Re}\Big[\,R(r_0)S(\theta_0)\,e^{im\phi_0}\,e^{-i\omega t}\Big]\nonumber\\
&=|A|\,e^{\,\mathrm{Im}\,\omega\, t}\cos\!\big(\mathrm{Re}\,\omega\, t-\delta_0\big),
\label{waveform}
\end{align}
where $|A|e^{i\delta_0}=R(r_0)S(\theta_0)e^{im\phi_0}$ is the amplitude and phase of the mode at the observation point, computed from the series \eqref{Leaver} and the spheroidal function. Figure~\ref{FigW} shows $\Psi(t)/|A|$ at $r_0=6M$, $\theta_0=\pi/2$, $\phi_0=0$ for $\ell=2$ and four configurations: the Schwarzschild black hole, a massive scalar field with $M\mu=0.25$, a Schwarzschild--MOG black hole with $\alpha=0.5$, and a Kerr black hole with $a/M=0.6$ (mode $m=2$). A smaller $|\mathrm{Im}\,\omega|$ gives a slower decay, and a different $\mathrm{Re}\,\omega$ a different period $T=2\pi/\mathrm{Re}\,\omega$. Figure~\ref{FigE} shows the envelope $e^{\mathrm{Im}\,\omega\,t}$ on a logarithmic scale, whose slope is the damping rate.
A single mode describes the ringdown stage only; the prompt response at early times and the late-time tail of the massive field are not contained in the QNM sum.

\section{Conclusions}\label{Sec7}

We have solved the Klein--Gordon equation for a massive scalar field coupled to the STVG vector field on the Kerr--MOG black hole. The angular equation is of spheroidal type with the separation constant $\lambda=E_{\ell m}(c)+a^2\mu^2$, and the radial equation was reduced to the confluent Heun equation, whose parameters $\gamma$, $\delta$, $\epsilon$ and the two residues $\Am$, $\Ap$ are given in closed form, Eqs.~\eqref{gam}--\eqref{eps} and \eqref{Am}--\eqref{Ap}. The solution that is ingoing at the event horizon is the confluent Heun function of Eq.~\eqref{Rsol}, and the quasinormal frequencies follow from the continued-fraction condition \eqref{CF}. The resulting spectrum shows that the MOG parameter lowers both the oscillation frequency and the damping rate, that the scalar mass raises the frequency and (apart from a very small non-monotonic region at small masses) weakens the damping, and that the effect of the mass is strongly enhanced at large $\alpha$. Rotation raises the frequency and lowers the damping of the co-rotating modes, as in Kerr spacetime.

The present analysis is limited to the fundamental mode and to a scalar field with the coupling $\tilde q=\sqrt\alpha\,\mu$. Natural extensions are the overtones, the late-time behavior of the massive field, and the dependence on the choice of the coupling.

\appendix

\section{Derivation of the Heun coefficients}\label{AppA}

Substituting \eqref{HeunAnsatz} into \eqref{Rz} gives for $U$ an equation with the coefficient of $U'$ equal to $\epsilon+(1+\gamma)/z+(1+\delta)/(z-1)$ and the potential term
\begin{equation}
W(z)=\phi''+\phi'^2+\Big(\frac1z+\frac1{z-1}\Big)\phi'+Q(z),
\end{equation}
where
\begin{equation}
\phi'=\frac\epsilon2+\frac{\gamma}{2z}+\frac{\delta}{2(z-1)},\quad
Q=\frac{\Pf^2}{\xi^2z^2(z-1)^2}-\frac{\Lambda}{z(z-1)} .
\end{equation}
$W$ has at most double poles at $z=0,1$. Their coefficients are $\gamma^2/4+\Pf(r_-)^2/\xi^2$ at $z=0$ and $\delta^2/4+\Pf(r_+)^2/\xi^2$ at $z=1$, which vanish for \eqref{gam}--\eqref{del}, and $W\to\epsilon^2/4+\xi^2(\omega^2-\mu^2)$ for $z\to\infty$, which vanishes for \eqref{eps}. Then $W=\Am/z+\Ap/(z-1)$, and
\begin{align}
\Am&=\tfrac12(1+\gamma)(\epsilon-\delta)-\tfrac12\gamma+\frac{2\Pf_-(\Pf_-+\xi\Pf'_-)}{\xi^2}+\Lambda_- ,\\
\Ap&=\tfrac12(1+\delta)(\epsilon+\gamma)+\tfrac12\delta+\frac{2\Pf_+(\xi\Pf'_+-\Pf_+)}{\xi^2}-\Lambda_+ ,
\end{align}
where $\Pf_\pm=\Pf(r_\pm)$, $\Pf'_\pm=\Pf'(r_\pm)$, $\Lambda_\pm=\Lambda(r_\pm)$. These follow term by term from the residues of $\phi''$, $\phi'^2$, $\phi'/z$, $\phi'/(z-1)$ and of $Q$ at $z=0$ and $z=1$: the first two terms of each line come from $\phi'^2+(1/z+1/(z-1))\phi'$, the third from the double-pole part of $Q$ (derivative of $\Pf^2/[\xi^2(z-1)^2]$ at $z=0$, of $\Pf^2/(\xi^2z^2)$ at $z=1$) and the last from the $\Lambda$ term. Using $\Pf_-=i\gamma\xi/2$ and $\Pf_+=i\delta\xi/2$, which is the definition \eqref{gam}--\eqref{del}, they simplify to Eqs.~\eqref{Am}--\eqref{Ap}.

\section{Complete tables}\label{AppB}

All entries are $M\omega=M\,\mathrm{Re}\,\omega+i\,M\,\mathrm{Im}\,\omega$ of the fundamental mode, as functions of the MOG parameter $\alpha$ (rows) and of the scalar mass $M\mu$ (columns).

\subsection{Schwarzschild--MOG ($a=0$)}
\begin{table*}[t]
\centering
\caption{Full data for $\ell=0$, $a=0$: $M\omega$ versus $\alpha$ (rows) and $M\mu$ (columns).}
\label{TabS0}
\footnotesize\setlength{\tabcolsep}{2pt}
\begin{tabular}{c|ccccc}
\hline\hline
$\alpha$ \textbackslash\ $M\mu$ & $0$ & $0.01$ & $0.025$ & $0.05$ & $0.075$ \\
\hline
$0$ & $0.11045-0.10490\,i$ & $0.11048-0.10481\,i$ & $0.11059-0.10438\,i$ & $0.11099-0.10285\,i$ & $0.11161-0.10031\,i$ \\
$0.05$ & $0.10609-0.10009\,i$ & $0.10630-0.10003\,i$ & $0.10670-0.09963\,i$ & $0.10760-0.09813\,i$ & $0.10873-0.09559\,i$ \\
$0.1$ & $0.10206-0.09569\,i$ & $0.10245-0.09566\,i$ & $0.10312-0.09529\,i$ & $0.10448-0.09380\,i$ & $0.10611-0.09126\,i$ \\
$0.2$ & $0.09490-0.08793\,i$ & $0.09560-0.08795\,i$ & $0.09675-0.08763\,i$ & $0.09896-0.08616\,i$ & $0.10147-0.08358\,i$ \\
$0.3$ & $0.08871-0.08131\,i$ & $0.08968-0.08136\,i$ & $0.09126-0.08107\,i$ & $0.09421-0.07961\,i$ & $0.09753-0.07699\,i$ \\
$0.5$ & $0.07852-0.07060\,i$ & $0.07995-0.07071\,i$ & $0.08225-0.07045\,i$ & $0.08648-0.06896\,i$ & $0.09119-0.06622\,i$ \\
$0.75$ & $0.06872-0.06053\,i$ & $0.07061-0.06068\,i$ & $0.07362-0.06044\,i$ & $0.07917-0.05887\,i$ & $0.08534-0.05594\,i$ \\
$1$ & $0.06113-0.05291\,i$ & $0.06338-0.05309\,i$ & $0.06698-0.05284\,i$ & $0.07362-0.05114\,i$ & $0.08103-0.04804\,i$ \\
\hline\hline
\end{tabular}
\end{table*}
\begin{table*}[t]
\centering
\caption{Full data for $\ell=1$, $a=0$: $M\omega$ versus $\alpha$ (rows) and $M\mu$ (columns).}
\label{TabS1}
\footnotesize\setlength{\tabcolsep}{2pt}
\begin{tabular}{c|ccccc}
\hline\hline
$\alpha$ \textbackslash\ $M\mu$ & $0$ & $0.025$ & $0.05$ & $0.1$ & $0.15$ \\
\hline
$0$ & $0.29294-0.09766\,i$ & $0.29322-0.09749\,i$ & $0.29405-0.09699\,i$ & $0.29742-0.09496\,i$ & $0.30304-0.09152\,i$ \\
$0.05$ & $0.28127-0.09324\,i$ & $0.28197-0.09311\,i$ & $0.28325-0.09263\,i$ & $0.28756-0.09063\,i$ & $0.29420-0.08720\,i$ \\
$0.1$ & $0.27053-0.08919\,i$ & $0.27163-0.08909\,i$ & $0.27332-0.08864\,i$ & $0.27851-0.08666\,i$ & $0.28611-0.08323\,i$ \\
$0.2$ & $0.25143-0.08205\,i$ & $0.25324-0.08200\,i$ & $0.25568-0.08159\,i$ & $0.26249-0.07964\,i$ & $0.27184-0.07620\,i$ \\
$0.3$ & $0.23493-0.07594\,i$ & $0.23736-0.07594\,i$ & $0.24048-0.07555\,i$ & $0.24873-0.07362\,i$ & $0.25967-0.07016\,i$ \\
$0.5$ & $0.20785-0.06605\,i$ & $0.21134-0.06612\,i$ & $0.21559-0.06576\,i$ & $0.22634-0.06383\,i$ & $0.24004-0.06030\,i$ \\
$0.75$ & $0.18186-0.05674\,i$ & $0.18640-0.05686\,i$ & $0.19181-0.05652\,i$ & $0.20515-0.05453\,i$ & $0.22174-0.05090\,i$ \\
$1$ & $0.16177-0.04968\,i$ & $0.16716-0.04983\,i$ & $0.17352-0.04948\,i$ & $0.18903-0.04742\,i$ & $0.20808-0.04368\,i$ \\
\hline\hline
\end{tabular}
\end{table*}
\begin{table*}[t]
\centering
\caption{Full data for $\ell=2$, $a=0$: $M\omega$ versus $\alpha$ (rows) and $M\mu$ (columns).}
\label{TabS2}
\footnotesize\setlength{\tabcolsep}{2pt}
\begin{tabular}{c|cccccc}
\hline\hline
$\alpha$ \textbackslash\ $M\mu$ & $0$ & $0.025$ & $0.05$ & $0.1$ & $0.15$ & $0.2$ \\
\hline
$0$ & $0.48364-0.09676\,i$ & $0.48384-0.09669\,i$ & $0.48443-0.09649\,i$ & $0.48680-0.09567\,i$ & $0.49076-0.09431\,i$ & $0.49633-0.09239\,i$ \\
$0.05$ & $0.46435-0.09239\,i$ & $0.46496-0.09234\,i$ & $0.46598-0.09216\,i$ & $0.46924-0.09138\,i$ & $0.47414-0.09003\,i$ & $0.48070-0.08812\,i$ \\
$0.1$ & $0.44660-0.08838\,i$ & $0.44759-0.08836\,i$ & $0.44901-0.08820\,i$ & $0.45311-0.08744\,i$ & $0.45889-0.08611\,i$ & $0.46637-0.08420\,i$ \\
$0.2$ & $0.41502-0.08132\,i$ & $0.41671-0.08133\,i$ & $0.41884-0.08120\,i$ & $0.42446-0.08048\,i$ & $0.43187-0.07917\,i$ & $0.44105-0.07726\,i$ \\
$0.3$ & $0.38776-0.07528\,i$ & $0.39005-0.07532\,i$ & $0.39283-0.07521\,i$ & $0.39980-0.07452\,i$ & $0.40865-0.07321\,i$ & $0.41938-0.07130\,i$ \\
$0.5$ & $0.34301-0.06550\,i$ & $0.34633-0.06559\,i$ & $0.35019-0.06550\,i$ & $0.35948-0.06484\,i$ & $0.37084-0.06353\,i$ & $0.38424-0.06159\,i$ \\
$0.75$ & $0.30008-0.05628\,i$ & $0.30442-0.05641\,i$ & $0.30937-0.05635\,i$ & $0.32104-0.05569\,i$ & $0.33501-0.05434\,i$ & $0.35120-0.05235\,i$ \\
$1$ & $0.26691-0.04929\,i$ & $0.27207-0.04944\,i$ & $0.27792-0.04939\,i$ & $0.29156-0.04871\,i$ & $0.30770-0.04732\,i$ & $0.32625-0.04527\,i$ \\
\hline\hline
\end{tabular}
\end{table*}
\begin{table*}[t]
\centering
\caption{Full data for $\ell=3$, $a=0$: $M\omega$ versus $\alpha$ (rows) and $M\mu$ (columns).}
\label{TabS3}
\footnotesize\setlength{\tabcolsep}{2pt}
\begin{tabular}{c|cccc}
\hline\hline
$\alpha$ \textbackslash\ $M\mu$ & $0$ & $0.05$ & $0.15$ & $0.25$ \\
\hline
$0$ & $0.67537-0.09650\,i$ & $0.67596-0.09636\,i$ & $0.68068-0.09521\,i$ & $0.69017-0.09291\,i$ \\
$0.05$ & $0.64841-0.09214\,i$ & $0.64983-0.09203\,i$ & $0.65633-0.09093\,i$ & $0.66774-0.08865\,i$ \\
$0.1$ & $0.62361-0.08815\,i$ & $0.62580-0.08807\,i$ & $0.63396-0.08701\,i$ & $0.64717-0.08474\,i$ \\
$0.2$ & $0.57950-0.08111\,i$ & $0.58308-0.08108\,i$ & $0.59426-0.08008\,i$ & $0.61077-0.07783\,i$ \\
$0.3$ & $0.54142-0.07509\,i$ & $0.54623-0.07510\,i$ & $0.56009-0.07414\,i$ & $0.57957-0.07189\,i$ \\
$0.5$ & $0.47892-0.06534\,i$ & $0.48579-0.06541\,i$ & $0.50428-0.06449\,i$ & $0.52889-0.06223\,i$ \\
$0.75$ & $0.41896-0.05615\,i$ & $0.42791-0.05627\,i$ & $0.45111-0.05536\,i$ & $0.48108-0.05304\,i$ \\
$1$ & $0.37264-0.04918\,i$ & $0.38326-0.04933\,i$ & $0.41037-0.04840\,i$ & $0.44483-0.04601\,i$ \\
\hline\hline
\end{tabular}
\end{table*}
\subsection{Kerr--MOG ($a\neq0$)}
\begin{table*}[t]
\centering
\caption{Full data for $\ell=2$, $m=2$, $a/M=0.2$: $M\omega$ versus $\alpha$ (rows) and $M\mu$ (columns).}
\label{TabK22_2}
\footnotesize\setlength{\tabcolsep}{2pt}
\begin{tabular}{c|ccccc}
\hline\hline
$\alpha$ \textbackslash\ $M\mu$ & $0$ & $0.025$ & $0.05$ & $0.1$ & $0.15$ \\
\hline
$0$ & $0.51712-0.09638\,i$ & $0.51729-0.09633\,i$ & $0.51782-0.09616\,i$ & $0.51990-0.09548\,i$ & $0.52339-0.09435\,i$ \\
$0.1$ & $0.47541-0.08802\,i$ & $0.47640-0.08800\,i$ & $0.47777-0.08786\,i$ & $0.48163-0.08723\,i$ & $0.48699-0.08612\,i$ \\
$0.2$ & $0.44012-0.08096\,i$ & $0.44182-0.08098\,i$ & $0.44393-0.08087\,i$ & $0.44935-0.08027\,i$ & $0.45636-0.07917\,i$ \\
$0.3$ & $0.40984-0.07493\,i$ & $0.41217-0.07497\,i$ & $0.41493-0.07488\,i$ & $0.42174-0.07431\,i$ & $0.43023-0.07320\,i$ \\
$0.5$ & $0.36055-0.06516\,i$ & $0.36393-0.06525\,i$ & $0.36779-0.06519\,i$ & $0.37696-0.06463\,i$ & $0.38801-0.06351\,i$ \\
$0.75$ & $0.31372-0.05597\,i$ & $0.31814-0.05609\,i$ & $0.32312-0.05605\,i$ & $0.33470-0.05549\,i$ & $0.34839-0.05433\,i$ \\
$1$ & $0.27785-0.04900\,i$ & $0.28311-0.04914\,i$ & $0.28899-0.04911\,i$ & $0.30256-0.04853\,i$ & $0.31845-0.04731\,i$ \\
\hline\hline
\end{tabular}
\end{table*}
\begin{table*}[t]
\centering
\caption{Full data for $\ell=2$, $m=2$, $a/M=0.4$: $M\omega$ versus $\alpha$ (rows) and $M\mu$ (columns).}
\label{TabK22_4}
\footnotesize\setlength{\tabcolsep}{2pt}
\begin{tabular}{c|ccccc}
\hline\hline
$\alpha$ \textbackslash\ $M\mu$ & $0$ & $0.025$ & $0.05$ & $0.1$ & $0.15$ \\
\hline
$0$ & $0.55965-0.09493\,i$ & $0.55979-0.09489\,i$ & $0.56024-0.09476\,i$ & $0.56201-0.09423\,i$ & $0.56497-0.09334\,i$ \\
$0.1$ & $0.51145-0.08678\,i$ & $0.51245-0.08677\,i$ & $0.51377-0.08666\,i$ & $0.51737-0.08617\,i$ & $0.52227-0.08529\,i$ \\
$0.2$ & $0.47110-0.07988\,i$ & $0.47283-0.07990\,i$ & $0.47491-0.07982\,i$ & $0.48012-0.07935\,i$ & $0.48673-0.07846\,i$ \\
$0.3$ & $0.43680-0.07397\,i$ & $0.43917-0.07402\,i$ & $0.44192-0.07395\,i$ & $0.44856-0.07349\,i$ & $0.45667-0.07260\,i$ \\
$0.5$ & $0.38155-0.06439\,i$ & $0.38500-0.06447\,i$ & $0.38888-0.06443\,i$ & $0.39793-0.06398\,i$ & $0.40866-0.06306\,i$ \\
$0.75$ & $0.32975-0.05534\,i$ & $0.33426-0.05546\,i$ & $0.33928-0.05543\,i$ & $0.35078-0.05497\,i$ & $0.36420-0.05400\,i$ \\
$1$ & $0.29053-0.04847\,i$ & $0.29588-0.04861\,i$ & $0.30182-0.04859\,i$ & $0.31534-0.04810\,i$ & $0.33098-0.04706\,i$ \\
\hline\hline
\end{tabular}
\end{table*}
\begin{table*}[t]
\centering
\caption{Full data for $\ell=2$, $m=2$, $a/M=0.6$: $M\omega$ versus $\alpha$ (rows) and $M\mu$ (columns).}
\label{TabK22_6}
\footnotesize\setlength{\tabcolsep}{2pt}
\begin{tabular}{c|ccccc}
\hline\hline
$\alpha$ \textbackslash\ $M\mu$ & $0$ & $0.025$ & $0.05$ & $0.1$ & $0.15$ \\
\hline
$0$ & $0.61736-0.09125\,i$ & $0.61748-0.09121\,i$ & $0.61784-0.09112\,i$ & $0.61926-0.09075\,i$ & $0.62163-0.09012\,i$ \\
$0.1$ & $0.55917-0.08383\,i$ & $0.56018-0.08383\,i$ & $0.56145-0.08375\,i$ & $0.56478-0.08339\,i$ & $0.56917-0.08275\,i$ \\
$0.2$ & $0.51129-0.07745\,i$ & $0.51306-0.07748\,i$ & $0.51513-0.07742\,i$ & $0.52012-0.07707\,i$ & $0.52628-0.07642\,i$ \\
$0.3$ & $0.47117-0.07193\,i$ & $0.47360-0.07197\,i$ & $0.47636-0.07193\,i$ & $0.48282-0.07159\,i$ & $0.49055-0.07091\,i$ \\
$0.5$ & $0.40759-0.06286\,i$ & $0.41114-0.06294\,i$ & $0.41506-0.06291\,i$ & $0.42401-0.06257\,i$ & $0.43441-0.06185\,i$ \\
$0.75$ & $0.34912-0.05420\,i$ & $0.35375-0.05431\,i$ & $0.35883-0.05430\,i$ & $0.37028-0.05394\,i$ & $0.38342-0.05315\,i$ \\
$1$ & $0.30554-0.04758\,i$ & $0.31103-0.04770\,i$ & $0.31703-0.04770\,i$ & $0.33053-0.04731\,i$ & $0.34594-0.04645\,i$ \\
\hline\hline
\end{tabular}
\end{table*}
\begin{table*}[t]
\centering
\caption{Full data for $\ell=2$, $m=2$, $a/M=0.8$: $M\omega$ versus $\alpha$ (rows) and $M\mu$ (columns).}
\label{TabK22_8}
\footnotesize\setlength{\tabcolsep}{2pt}
\begin{tabular}{c|ccccc}
\hline\hline
$\alpha$ \textbackslash\ $M\mu$ & $0$ & $0.025$ & $0.05$ & $0.1$ & $0.15$ \\
\hline
$0$ & $0.70682-0.08152\,i$ & $0.70691-0.08150\,i$ & $0.70715-0.08145\,i$ & $0.70814-0.08125\,i$ & $0.70979-0.08090\,i$ \\
$0.1$ & $0.62949-0.07669\,i$ & $0.63052-0.07669\,i$ & $0.63174-0.07665\,i$ & $0.63476-0.07644\,i$ & $0.63857-0.07606\,i$ \\
$0.2$ & $0.56828-0.07197\,i$ & $0.57011-0.07199\,i$ & $0.57217-0.07196\,i$ & $0.57694-0.07174\,i$ & $0.58261-0.07133\,i$ \\
$0.3$ & $0.51842-0.06757\,i$ & $0.52095-0.06760\,i$ & $0.52373-0.06758\,i$ & $0.53004-0.06736\,i$ & $0.53734-0.06691\,i$ \\
$0.5$ & $0.44179-0.05988\,i$ & $0.44546-0.05994\,i$ & $0.44945-0.05993\,i$ & $0.45833-0.05970\,i$ & $0.46841-0.05919\,i$ \\
$0.75$ & $0.37356-0.05216\,i$ & $0.37834-0.05225\,i$ & $0.38351-0.05225\,i$ & $0.39495-0.05199\,i$ & $0.40783-0.05140\,i$ \\
$1$ & $0.32394-0.04607\,i$ & $0.32959-0.04618\,i$ & $0.33570-0.04618\,i$ & $0.34921-0.04589\,i$ & $0.36441-0.04522\,i$ \\
\hline\hline
\end{tabular}
\end{table*}
\begin{table*}[t]
\centering
\caption{Full data for $\ell=2$, $m=0$, $a/M=0.2$: $M\omega$ versus $\alpha$ (rows) and $M\mu$ (columns).}
\label{TabK20_2}
\footnotesize\setlength{\tabcolsep}{2pt}
\begin{tabular}{c|ccccc}
\hline\hline
$\alpha$ \textbackslash\ $M\mu$ & $0$ & $0.025$ & $0.05$ & $0.1$ & $0.15$ \\
\hline
$0$ & $0.48491-0.09646\,i$ & $0.48511-0.09639\,i$ & $0.48570-0.09619\,i$ & $0.48805-0.09539\,i$ & $0.49199-0.09404\,i$ \\
$0.1$ & $0.44763-0.08813\,i$ & $0.44863-0.08811\,i$ & $0.45004-0.08795\,i$ & $0.45413-0.08720\,i$ & $0.45990-0.08588\,i$ \\
$0.2$ & $0.41588-0.08111\,i$ & $0.41756-0.08112\,i$ & $0.41970-0.08099\,i$ & $0.42531-0.08027\,i$ & $0.43270-0.07897\,i$ \\
$0.3$ & $0.38848-0.07510\,i$ & $0.39077-0.07514\,i$ & $0.39355-0.07503\,i$ & $0.40051-0.07434\,i$ & $0.40935-0.07305\,i$ \\
$0.5$ & $0.34353-0.06536\,i$ & $0.34685-0.06545\,i$ & $0.35071-0.06537\,i$ & $0.36000-0.06471\,i$ & $0.37136-0.06341\,i$ \\
$0.75$ & $0.30045-0.05618\,i$ & $0.30479-0.05631\,i$ & $0.30975-0.05624\,i$ & $0.32142-0.05559\,i$ & $0.33537-0.05425\,i$ \\
$1$ & $0.26718-0.04921\,i$ & $0.27235-0.04936\,i$ & $0.27819-0.04931\,i$ & $0.29184-0.04863\,i$ & $0.30797-0.04725\,i$ \\
\hline\hline
\end{tabular}
\end{table*}
\begin{table*}[t]
\centering
\caption{Full data for $\ell=2$, $m=0$, $a/M=0.4$: $M\omega$ versus $\alpha$ (rows) and $M\mu$ (columns).}
\label{TabK20_4}
\footnotesize\setlength{\tabcolsep}{2pt}
\begin{tabular}{c|ccccc}
\hline\hline
$\alpha$ \textbackslash\ $M\mu$ & $0$ & $0.025$ & $0.05$ & $0.1$ & $0.15$ \\
\hline
$0$ & $0.48886-0.09547\,i$ & $0.48905-0.09540\,i$ & $0.48963-0.09521\,i$ & $0.49194-0.09444\,i$ & $0.49580-0.09314\,i$ \\
$0.1$ & $0.45084-0.08732\,i$ & $0.45183-0.08729\,i$ & $0.45324-0.08714\,i$ & $0.45729-0.08641\,i$ & $0.46300-0.08514\,i$ \\
$0.2$ & $0.41852-0.08042\,i$ & $0.42021-0.08044\,i$ & $0.42234-0.08031\,i$ & $0.42793-0.07962\,i$ & $0.43526-0.07836\,i$ \\
$0.3$ & $0.39068-0.07452\,i$ & $0.39299-0.07456\,i$ & $0.39576-0.07445\,i$ & $0.40271-0.07378\,i$ & $0.41151-0.07253\,i$ \\
$0.5$ & $0.34513-0.06492\,i$ & $0.34846-0.06501\,i$ & $0.35233-0.06493\,i$ & $0.36161-0.06429\,i$ & $0.37293-0.06302\,i$ \\
$0.75$ & $0.30157-0.05586\,i$ & $0.30593-0.05599\,i$ & $0.31089-0.05593\,i$ & $0.32256-0.05528\,i$ & $0.33649-0.05397\,i$ \\
$1$ & $0.26800-0.04897\,i$ & $0.27318-0.04912\,i$ & $0.27904-0.04906\,i$ & $0.29268-0.04840\,i$ & $0.30880-0.04704\,i$ \\
\hline\hline
\end{tabular}
\end{table*}
\begin{table*}[t]
\centering
\caption{Full data for $\ell=2$, $m=0$, $a/M=0.6$: $M\omega$ versus $\alpha$ (rows) and $M\mu$ (columns).}
\label{TabK20_6}
\footnotesize\setlength{\tabcolsep}{2pt}
\begin{tabular}{c|ccccc}
\hline\hline
$\alpha$ \textbackslash\ $M\mu$ & $0$ & $0.025$ & $0.05$ & $0.1$ & $0.15$ \\
\hline
$0$ & $0.49594-0.09348\,i$ & $0.49612-0.09342\,i$ & $0.49668-0.09324\,i$ & $0.49891-0.09253\,i$ & $0.50264-0.09133\,i$ \\
$0.1$ & $0.45653-0.08572\,i$ & $0.45753-0.08570\,i$ & $0.45893-0.08555\,i$ & $0.46292-0.08487\,i$ & $0.46852-0.08369\,i$ \\
$0.2$ & $0.42318-0.07910\,i$ & $0.42488-0.07912\,i$ & $0.42701-0.07900\,i$ & $0.43256-0.07835\,i$ & $0.43980-0.07716\,i$ \\
$0.3$ & $0.39456-0.07341\,i$ & $0.39688-0.07345\,i$ & $0.39966-0.07335\,i$ & $0.40657-0.07272\,i$ & $0.41529-0.07153\,i$ \\
$0.5$ & $0.34791-0.06412\,i$ & $0.35126-0.06420\,i$ & $0.35514-0.06412\,i$ & $0.36440-0.06351\,i$ & $0.37567-0.06229\,i$ \\
$0.75$ & $0.30350-0.05528\,i$ & $0.30789-0.05540\,i$ & $0.31286-0.05534\,i$ & $0.32453-0.05472\,i$ & $0.33842-0.05346\,i$ \\
$1$ & $0.26941-0.04854\,i$ & $0.27462-0.04868\,i$ & $0.28048-0.04863\,i$ & $0.29413-0.04798\,i$ & $0.31022-0.04666\,i$ \\
\hline\hline
\end{tabular}
\end{table*}
\begin{table*}[t]
\centering
\caption{Full data for $\ell=2$, $m=0$, $a/M=0.8$: $M\omega$ versus $\alpha$ (rows) and $M\mu$ (columns).}
\label{TabK20_8}
\footnotesize\setlength{\tabcolsep}{2pt}
\begin{tabular}{c|ccccc}
\hline\hline
$\alpha$ \textbackslash\ $M\mu$ & $0$ & $0.025$ & $0.05$ & $0.1$ & $0.15$ \\
\hline
$0$ & $0.50712-0.08967\,i$ & $0.50730-0.08962\,i$ & $0.50782-0.08947\,i$ & $0.50993-0.08885\,i$ & $0.51344-0.08782\,i$ \\
$0.1$ & $0.46539-0.08277\,i$ & $0.46639-0.08275\,i$ & $0.46778-0.08262\,i$ & $0.47168-0.08202\,i$ & $0.47711-0.08097\,i$ \\
$0.2$ & $0.43035-0.07676\,i$ & $0.43207-0.07677\,i$ & $0.43419-0.07666\,i$ & $0.43967-0.07607\,i$ & $0.44678-0.07500\,i$ \\
$0.3$ & $0.40046-0.07150\,i$ & $0.40280-0.07153\,i$ & $0.40558-0.07144\,i$ & $0.41246-0.07086\,i$ & $0.42107-0.06977\,i$ \\
$0.5$ & $0.35208-0.06277\,i$ & $0.35546-0.06285\,i$ & $0.35935-0.06277\,i$ & $0.36860-0.06220\,i$ & $0.37978-0.06107\,i$ \\
$0.75$ & $0.30637-0.05436\,i$ & $0.31078-0.05446\,i$ & $0.31578-0.05441\,i$ & $0.32744-0.05381\,i$ & $0.34128-0.05262\,i$ \\
$1$ & $0.27147-0.04786\,i$ & $0.27671-0.04799\,i$ & $0.28260-0.04794\,i$ & $0.29626-0.04731\,i$ & $0.31231-0.04605\,i$ \\
\hline\hline
\end{tabular}
\end{table*}
\begin{table*}[t]
\centering
\caption{Full data for $\ell=1$, $m=1$, $a/M=0.2$: $M\omega$ versus $\alpha$ (rows) and $M\mu$ (columns).}
\label{TabK11_2}
\footnotesize\setlength{\tabcolsep}{2pt}
\begin{tabular}{c|cccc}
\hline\hline
$\alpha$ \textbackslash\ $M\mu$ & $0$ & $0.025$ & $0.05$ & $0.1$ \\
\hline
$0$ & $0.31004-0.09725\,i$ & $0.31030-0.09710\,i$ & $0.31106-0.09667\,i$ & $0.31412-0.09492\,i$ \\
$0.1$ & $0.28525-0.08880\,i$ & $0.28634-0.08872\,i$ & $0.28798-0.08833\,i$ & $0.29290-0.08662\,i$ \\
$0.2$ & $0.26425-0.08168\,i$ & $0.26606-0.08165\,i$ & $0.26847-0.08129\,i$ & $0.27504-0.07960\,i$ \\
$0.3$ & $0.24621-0.07559\,i$ & $0.24867-0.07560\,i$ & $0.25175-0.07527\,i$ & $0.25979-0.07358\,i$ \\
$0.5$ & $0.21680-0.06573\,i$ & $0.22033-0.06580\,i$ & $0.22457-0.06550\,i$ & $0.23514-0.06379\,i$ \\
$0.75$ & $0.18882-0.05645\,i$ & $0.19342-0.05657\,i$ & $0.19883-0.05627\,i$ & $0.21201-0.05451\,i$ \\
$1$ & $0.16735-0.04941\,i$ & $0.17281-0.04956\,i$ & $0.17918-0.04926\,i$ & $0.19455-0.04741\,i$ \\
\hline\hline
\end{tabular}
\end{table*}
\begin{table*}[t]
\centering
\caption{Full data for $\ell=1$, $m=1$, $a/M=0.4$: $M\omega$ versus $\alpha$ (rows) and $M\mu$ (columns).}
\label{TabK11_4}
\footnotesize\setlength{\tabcolsep}{2pt}
\begin{tabular}{c|cccc}
\hline\hline
$\alpha$ \textbackslash\ $M\mu$ & $0$ & $0.025$ & $0.05$ & $0.1$ \\
\hline
$0$ & $0.33157-0.09579\,i$ & $0.33179-0.09567\,i$ & $0.33247-0.09532\,i$ & $0.33518-0.09388\,i$ \\
$0.1$ & $0.30350-0.08757\,i$ & $0.30458-0.08750\,i$ & $0.30616-0.08718\,i$ & $0.31078-0.08577\,i$ \\
$0.2$ & $0.27994-0.08061\,i$ & $0.28177-0.08059\,i$ & $0.28413-0.08030\,i$ & $0.29043-0.07889\,i$ \\
$0.3$ & $0.25986-0.07465\,i$ & $0.26235-0.07467\,i$ & $0.26540-0.07440\,i$ & $0.27321-0.07298\,i$ \\
$0.5$ & $0.22744-0.06498\,i$ & $0.23102-0.06505\,i$ & $0.23525-0.06480\,i$ & $0.24563-0.06335\,i$ \\
$0.75$ & $0.19694-0.05585\,i$ & $0.20161-0.05597\,i$ & $0.20702-0.05572\,i$ & $0.22005-0.05419\,i$ \\
$1$ & $0.17378-0.04892\,i$ & $0.17931-0.04906\,i$ & $0.18569-0.04881\,i$ & $0.20093-0.04718\,i$ \\
\hline\hline
\end{tabular}
\end{table*}
\begin{table*}[t]
\centering
\caption{Full data for $\ell=1$, $m=1$, $a/M=0.6$: $M\omega$ versus $\alpha$ (rows) and $M\mu$ (columns).}
\label{TabK11_6}
\footnotesize\setlength{\tabcolsep}{2pt}
\begin{tabular}{c|cccc}
\hline\hline
$\alpha$ \textbackslash\ $M\mu$ & $0$ & $0.025$ & $0.05$ & $0.1$ \\
\hline
$0$ & $0.36028-0.09224\,i$ & $0.36048-0.09215\,i$ & $0.36105-0.09189\,i$ & $0.36335-0.09081\,i$ \\
$0.1$ & $0.32729-0.08473\,i$ & $0.32837-0.08468\,i$ & $0.32987-0.08444\,i$ & $0.33415-0.08335\,i$ \\
$0.2$ & $0.30000-0.07828\,i$ & $0.30185-0.07827\,i$ & $0.30417-0.07804\,i$ & $0.31018-0.07694\,i$ \\
$0.3$ & $0.27704-0.07269\,i$ & $0.27957-0.07271\,i$ & $0.28259-0.07250\,i$ & $0.29015-0.07137\,i$ \\
$0.5$ & $0.24049-0.06352\,i$ & $0.24413-0.06359\,i$ & $0.24836-0.06340\,i$ & $0.25855-0.06221\,i$ \\
$0.75$ & $0.20666-0.05477\,i$ & $0.21141-0.05489\,i$ & $0.21684-0.05469\,i$ & $0.22972-0.05340\,i$ \\
$1$ & $0.18131-0.04808\,i$ & $0.18694-0.04822\,i$ & $0.19336-0.04800\,i$ & $0.20847-0.04661\,i$ \\
\hline\hline
\end{tabular}
\end{table*}
\begin{table*}[t]
\centering
\caption{Full data for $\ell=1$, $m=1$, $a/M=0.8$: $M\omega$ versus $\alpha$ (rows) and $M\mu$ (columns).}
\label{TabK11_8}
\footnotesize\setlength{\tabcolsep}{2pt}
\begin{tabular}{c|cccc}
\hline\hline
$\alpha$ \textbackslash\ $M\mu$ & $0$ & $0.025$ & $0.05$ & $0.1$ \\
\hline
$0$ & $0.40327-0.08313\,i$ & $0.40342-0.08308\,i$ & $0.40385-0.08292\,i$ & $0.40561-0.08226\,i$ \\
$0.1$ & $0.36132-0.07803\,i$ & $0.36241-0.07801\,i$ & $0.36383-0.07785\,i$ & $0.36768-0.07714\,i$ \\
$0.2$ & $0.32773-0.07313\,i$ & $0.32962-0.07312\,i$ & $0.33188-0.07297\,i$ & $0.33756-0.07221\,i$ \\
$0.3$ & $0.30013-0.06859\,i$ & $0.30271-0.06861\,i$ & $0.30572-0.06846\,i$ & $0.31299-0.06766\,i$ \\
$0.5$ & $0.25729-0.06072\,i$ & $0.26102-0.06079\,i$ & $0.26527-0.06064\,i$ & $0.27526-0.05974\,i$ \\
$0.75$ & $0.21872-0.05286\,i$ & $0.22358-0.05296\,i$ & $0.22906-0.05281\,i$ & $0.24179-0.05179\,i$ \\
$1$ & $0.19042-0.04667\,i$ & $0.19618-0.04680\,i$ & $0.20265-0.04663\,i$ & $0.21764-0.04548\,i$ \\
\hline\hline
\end{tabular}
\end{table*}

\bibliography{bibliography}

\end{document}